\documentclass[10pt,conference]{IEEEtran}
\IEEEoverridecommandlockouts
\usepackage{amsmath,amsfonts}
\usepackage{graphicx}
\usepackage[linesnumbered,ruled,vlined]{algorithm2e}
\usepackage{textcomp}
\usepackage{xcolor}
\usepackage{amssymb}
\usepackage{booktabs}
\usepackage{makecell}
\usepackage{multirow}
\usepackage{hyperref}
\usepackage{balance}
\usepackage{footmisc}
\usepackage{xspace}
\usepackage[most]{tcolorbox}
\usepackage{textcomp}
\usepackage{listings}
\usepackage{url}
\usepackage{subcaption}
\usepackage{enumitem}
\usepackage{tikz}
\usetikzlibrary{shapes.geometric, arrows.meta, positioning, fit, backgrounds, calc, shadows}

\newboolean{showcomments}
\setboolean{showcomments}{true}         
\ifthenelse{\boolean{showcomments}}
  {\newcommand{\nb}[2]{
  \fbox{\bfseries\sffamily\scriptsize#1}
     {\sf\small$\blacktriangleright$\textit{\textcolor{red}{#2}}$\blacktriangleleft$}
   }
  }
  {\newcommand{\nb}[2]{}
   
  }
  
\newcommand{\name}{SpecMut\xspace}

\newcommand\new[1]{{\color{black}#1}}

\def\BibTeX{{\rm B\kern-.05em{\sc i\kern-.025em b}\kern-.08em
    T\kern-.1667em\lower.7ex\hbox{E}\kern-.125emX}}
\begin{document}

\title{Rethinking Mutation Testing When the Natural Language Specification Is the Program}


\author{
\IEEEauthorblockN{Jinhan Kim and Paolo Tonella}
\IEEEauthorblockA{
Università della Svizzera italiana (USI)\\
Lugano, Switzerland\\
jinhan.kim@usi.ch, paolo.tonella@usi.ch
}
}

\maketitle

\thispagestyle{plain}
\pagestyle{plain}

\begin{abstract}
In AI-assisted software development, developers increasingly write, review, and revise natural language (NL) specifications while implementations are regenerated from them. This shift raises a specification-adequacy question: \textit{do the tests exercise what the specification says?} We propose \name, which injects small faults into an NL specification, regenerates code from each mutated specification, executes the tests, and maps killed mutants back to specification clauses and tests. The resulting clause-test matrix yields Specification Coverage (SC), measuring which clauses have killed-mutant evidence, and Grounding Ratio (GR), measuring which tests are affected by killed clause mutations.

We evaluate \name on LiveCodeBench and HumanEval+. Across 207 reference-valid benchmark tasks, \name produces 1,930 clauses and 4,090 evaluable NL-spec mutants. Benchmark tests kill 1,562 mutants, with a mean GR of 92.0\% but a mean SC of only 39.4\%, showing that strong tests can still leave many specification clauses without killed-mutant evidence. 
Survivor diagnosis shows why: most survivors are not direct weak-test signals, but cases where the generated program does not faithfully reflect the mutated requirement. Diagnosis also changes the action: some survivors guide tests that improve SC, while many others reveal redundant specification context or generator insensitivity to stated requirements.
\end{abstract}

\begin{IEEEkeywords}
large language models, code generation, mutation testing, natural language specification, test adequacy
\end{IEEEkeywords}


\section{Introduction}
\label{sec:intro}

Ammann \& Black~\cite{ammann1999specification} observed in 1999 that \textit{``A test set with better coverage of the specification is likely to more accurately assess the quality of a piece of software.''} That observation was made in the context of formal specifications, where model checkers could automate the assessment. Over two decades later, Monperrus~\cite{monperrus2026bootstrapping} argues that \textit{``The specification is the program''}; if so, specification coverage is no longer merely desirable but essential. Piskala~\cite{piskala2026sdd} formalises this view: the specification is authoritative, code is derivative, and the bottleneck moves to specification quality. Yet these arguments leave open how to measure whether a test suite adequately covers the specification. If quality assurance is adopted to ensure correctness in a specification-first setting, we need a method that measures how well tests exercise the specification rather than the generated code.

In AI-assisted software development~\cite{he2025llm}, a developer (possibly supported by an AI agent/LLM) writes a Natural Language (NL) specification (spec, for short) $S$, and an LLM generates one or both of the program $P$ and the test suite $T$~\cite{chen2021codex,li2023starcoder}. The developer controls $S$; every other artefact is derived from it. This raises a question: \textit{does $T$ exercise what $S$ says?} Two concerns follow. First, tests may miss dimensions that $S$ specifies, leaving specified behaviours untested. Second, tests may assert behaviours that $S$ does not specify at all. Recent empirical evidence shows that this second concern is not hypothetical: Konstantinou et al.~\cite{konstantinou2024} found that LLM-generated tests often reproduce what the given/generated program does, rather than what the program should do (as written in the specification).

These concerns suggest a counterfactual view of specification adequacy. If a requirement in $S$ were changed, \textit{would $T$ observe the resulting behavioural difference}, or \textit{would the tests continue to pass because they are tied only to the current generated program?} Mutation testing~\cite{offutt1992} offers a natural measurement principle for this question: seed small faults into the artefact under test and ask whether tests detect them. In this paper, the artefact under test is the NL specification itself. We therefore create an NL-spec mutant $S_m$ by applying a small fault to $S$, regenerate a mutant program $P_m$ from $S_m$, and execute $T$ on $P_m$. This changes a central assumption of conventional code mutation testing. A code mutant directly changes the executable artefact; an NL-spec mutant must first be interpreted by the LLM, reflected in regenerated code, produce an observable output difference, and then be caught by a test. A surviving NL-spec mutant can therefore indicate weak tests, redundant specification text, mutation-not-reflected generation, generator-fidelity failures, or genuine semantic equivalence. The adequacy question becomes end-to-end sensitivity to specification changes, not only fault detection.

This formulation preserves two assumptions from classical mutation testing, but shifts both from code to specifications. First, mutation testing is usually motivated by the competent programmer hypothesis: the artefact under test is close to the intended behaviour, and mutants represent small plausible mistakes rather than arbitrary changes~\cite{jia2010analysis}. For testing NL specifications, this becomes an analogous assumption about the specifier: the original specification is close to the developer's intent, and mutants simulate small developer mistakes in that specification. Second, mutation analysis requires a trusted baseline. Conventional mutation experiments often assume a clean program, and prior work shows that conclusions about coverage and fault revelation can be sensitive to how this baseline assumption is handled~\cite{chekam2017empirical}. For the NL-spec mutation, the corresponding assumption is a clean specification assumption: $S$ is treated as the intended specification only after it yields a passing reference program.

We present \name, which mutates the NL specification and runs tests on programs regenerated from the mutated specifications.\footnote{Unless stated otherwise, a \textit{mutant} is a mutated NL specification $S_m$, while a \textit{mutant program} is the program $P_m$ generated from it.} \name first decomposes $S$ into clauses, each intended to capture one behavioural obligation or constraint. It then applies mutation operators that simulate common requirement mistakes, such as weakened constraints, negated conditions, perturbed bounds, or inconsistencies between requirements and examples. For each mutant, \name records whether the tests kill the generated mutant program and maps that evidence back to the mutated clause, producing a \textit{clause-test matrix}. From this matrix, \name reports clause-level specification coverage (SC), the fraction of clauses with at least one killed mutant, and grounding ratio (GR), the fraction of tests whose outcome changes under at least one mutation.

\begin{figure}[t]
\centering
\includegraphics[width=\columnwidth]{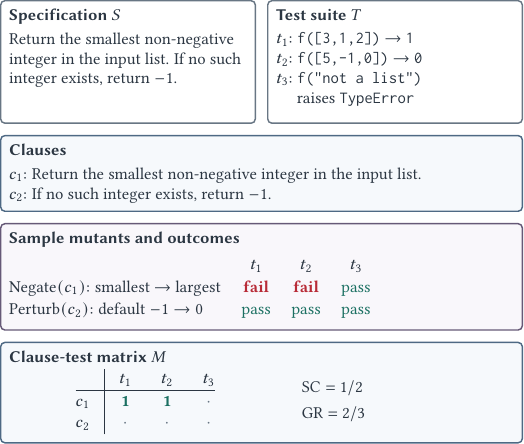}
\caption{An example of a clause-test matrix of \name.}
\label{fig:example_matrix}
\end{figure}

Figure~\ref{fig:example_matrix} shows an example. Clause $c_1$ is covered because mutating ``smallest'' to ``largest'' changes the outputs checked by $t_1$ and $t_2$, so the row for $c_1$ contains killed-test links. Clause $c_2$ is not covered because the test suite contains no input for the case in which no non-negative value exists; its mutant therefore survives under the available tests. From the specification side, only one of the two clauses has test-sensitive evidence, so $\text{SC}=1/2$. The same matrix also shows the test-grounding view. Test $t_3$ passes, but it checks type-validation behaviour that is not stated in $S$. No killed clause mutation changes the outcome of $t_3$, so its column has no grounding evidence in the matrix. This does not prove that $t_3$ is useless; it shows that the current mutation evidence does not connect $t_3$ to any stated clause. Thus $\text{GR}=2/3$ as only $t_1$ and $t_2$ are affected by some killed clause mutation.

In addition, the surviving $c_2$ mutant also illustrates why survival needs further diagnosis. In this example, the likely explanation is a missing test for the case where the input contains no non-negative integer. In LLM-based code generation, however, the same survived outcome can arise for several different reasons: the LLM may ignore the changed wording, redundant specification text may preserve the original request, the generated program may change for a reason unrelated to the mutation, or the mutation may be behaviourally benign. These cases imply different developer actions, so \name treats survivor diagnosis as part of the pipeline rather than as an afterthought to mutation testing.

We evaluate \name on two code-generation benchmarks: LiveCodeBench~\cite{jain2025livecodebench} and HumanEval+~\cite{liu2023evalplus}. Our study yields three main findings. First, strong benchmark suites do not imply broad specification coverage. Across 4,090 evaluable NL-spec mutants, the benchmark tests kill 1,562 mutants, but mean SC is only 39.4\%, whereas mean GR is 92.0\%. This gap shows that many tests are grounded in central task behaviour, while large parts of the decomposed specification still lack killed-mutant evidence. Second, survivor diagnosis changes the interpretation of mutation outcomes. Most surviving mutants are not direct weak-test signals: they arise because the generated program does not faithfully reflect the mutated requirement. Third, diagnosis changes the appropriate developer action. Targeted test generation uses surviving mutants to improve SC by covering clauses that previously had no killed-mutant evidence. Many other surviving mutants require a different interpretation: among 2,392 survivors where the changed requirement had not faithfully shaped the generated program, explicitly repeating and highlighting that requirement before regeneration changed the generator's behaviour in only 260 cases. These cases are not primarily test-suite failures. They expose clauses that do not independently control generation, redundant context that preserves the original behaviour, or generator insensitivity to local requirement changes. \name therefore converts surviving mutants into actionable developer signals: which parts of the specification need stronger tests, which parts need clearer wording, and which parts reveal LLM insensitivity rather than test weakness.



\section{Related Work}
\label{sec:related}

\subsection{Specification-Centred Testing}

In the context of formal specifications, specification coverage has long treated the specification as the artefact against which tests should be assessed~\cite{ammann1999specification,budd1985,black2000}. This line of work provides the closest classical precedent for \name: faults are introduced at the specification level, and tests are evaluated by whether they expose the resulting behavioural differences. The key difference is the execution model. Prior techniques assume formal specifications, predicates, state machines, or model-checker inputs whose semantics can be transformed and analysed directly. \name operates on NL specifications, where a textual mutation becomes observable only if an LLM interprets it, regenerates code accordingly, and the tests expose the resulting behaviour. Thus, \name preserves the specification-coverage principle, but measures it across the specification, generator, and test pipeline.

Related techniques derive test oracles from requirements and documentation~\cite{molinelli2025tratto}, or use structured natural language to reason about program correctness~\cite{bouras2025hoareprompt}. These approaches strengthen the role of specifications as a source of truth, but they mainly translate or align specifications. \name is intervention-based: it mutates specification clauses and observes which tests react. This gives evidence not only about whether a specification can be mapped to code, but about whether the current tests would notice if a stated requirement were wrong.

\subsection{Mutation with LLMs and NL Intent}

Recent work has brought LLMs into mutation testing to generate more realistic code mutants, guide test generation, and approximate equivalent-mutant detection~\cite{degiovanni2022mubert,tip2025llmorpheus,wang2026smart,harman2025mutation,tian2024large}. Their mutation target, however, remains the program or the test-generation process around the program. \name moves the target one level earlier, to the NL specification from which the program is generated. A killed mutant then means that a specification fault propagated through generation and was detected; a survivor may instead point to weak tests, redundant specification text, generator insensitivity, or an equivalent mutation.

The closest prior work uses NL intent as a route to program mutants. Hamidi et al.~\cite{hamidi2025intent} mutate NL programming intents and use LLMs to obtain program mutants. Round-trip mutation testing extends this idea to code without developer-written descriptions by translating code to NL intent and back to code~\cite{hamidi2026round}. In both cases, the artefact under test remains the code, and the goal is to obtain useful program mutants for conventional mutation analysis. \name instead targets the NL specification itself, yielding a clause-level view of which stated requirements the tests exercise.

\subsection{Prompt Defects}

Empirical studies of LLM-based code generation show that prompt wording, specificity, ambiguity, contradiction, incompleteness, and underspecification can substantially affect generated code~\cite{midolo2025guidelines,yang2025underspec,zi2025specificity,larbi2025prompts,akli2026defective}. These studies motivate our fault model: NL specification defects are real causes of generation failures, not arbitrary textual noise. Motivated by these studies, \name uses related perturbations for measurement, asking whether a concrete test suite is sensitive to plausible specification faults.

Specification repair is also related~\cite{jia2025automated,tian2025fixing}. Jia et al.~\cite{jia2025automated} expose ambiguity by sampling multiple plausible implementations from a description and revising the description to reduce ambiguity. \name uses this insight differently: it injects controlled faults into $S$ and measures whether they propagate through the generator and are detected by $T$. Repair work asks how to improve a specification; \name asks how well the existing tests and generator respond when the specification changes.


\section{\name}
\label{sec:approach}

This section introduces \name, a mutation-testing technique whose artefact under test is an NL specification rather than source code. Like classical mutation testing, \name assumes a clean original artefact; in our setting, this becomes a clean specification assumption. Given a specification $S$, a test suite $T$, a mutation operator set $\mathcal{O}$, an LLM code generator $\mathcal{G}$, a clause decomposer $\mathcal{D}$, a mutator $\mathcal{U}$, and an LLM-based judge $\mathcal{J}$, \name first checks that the reference program $P=\mathcal{G}(S)$ passes $T$. The decomposer maps $S$ to behavioural clauses, and the mutator instantiates operators using deterministic rules or LLM-guided mutations. \name then mutates clauses of $S$, regenerates mutant programs from the mutated specifications, executes $T$ on those programs, and interprets the resulting killed and surviving mutants.

\begin{figure*}[!ht]
\centering
\includegraphics[width=\textwidth]{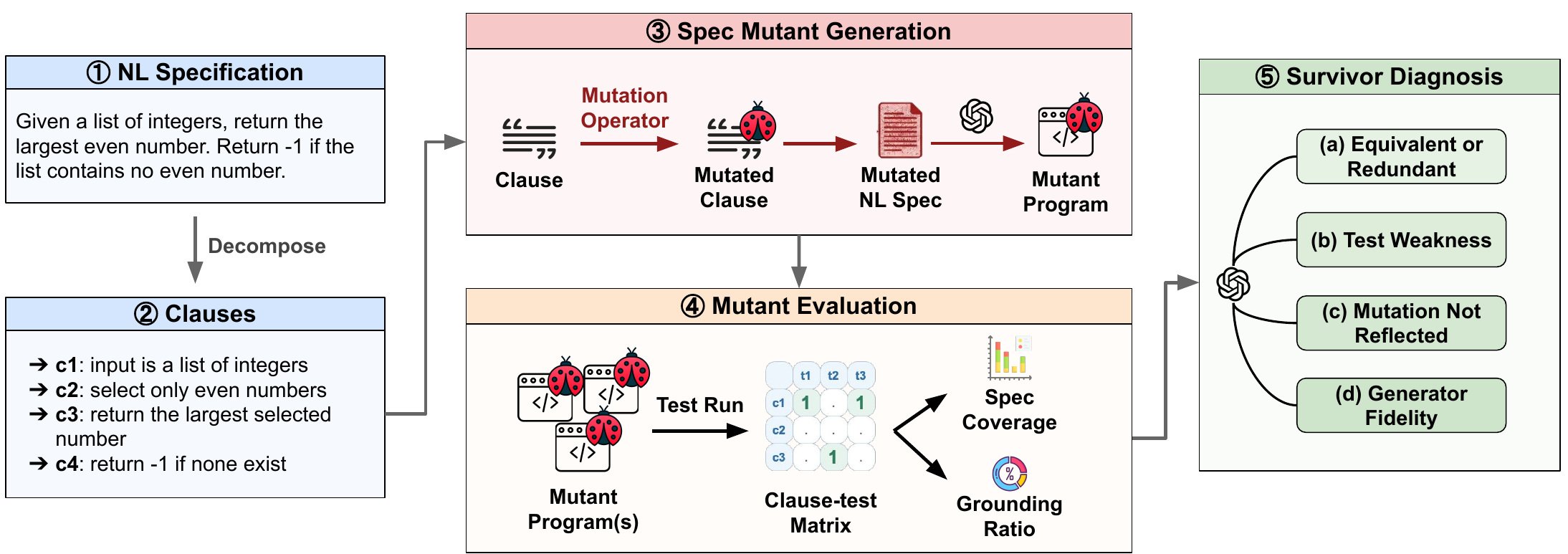}
\caption{Overview of \name.}
\label{fig:smt_overview}
\end{figure*}

Figure~\ref{fig:smt_overview} summarises the workflow. The \textit{NL Specification} and \textit{Clauses} components show how the original statement is decomposed into coverage units. The \textit{Spec Mutant Generation} component shows how a clause is mutated, inserted back into the NL specification, and translated into a mutant program. The \textit{Mutant Evaluation} component shows how tests run on mutant programs, killed outcomes are aggregated into a clause-test matrix, and the matrix yields SC and GR. The \textit{Survivor Diagnosis} component separately analyses surviving mutants and routes them to follow-up actions.

\subsection{Algorithm}
\label{sec:algo}

\begin{algorithm}[t]
\caption{\name}
\label{alg:pipeline}
\small
\SetAlgoLined
\LinesNotNumbered
\KwIn{Specification $S$, test suite $T$, mutation operator set $\mathcal{O}$, generator $\mathcal{G}$, clause decomposer $\mathcal{D}$, mutator $\mathcal{U}$, LLM-based judge $\mathcal{J}$}
\KwOut{Mutant outcomes, clause-test matrix $M$, SC, GR, survivor diagnosis records $\mathcal{R}$}
\lnl{line:refgen}$P \leftarrow \mathcal{G}(S)$\;
\lnl{line:refguard}\lIf{$P$ fails $T$}{skip task}
\lnl{line:decompose}$\mathcal{C} \leftarrow \mathcal{D}(S)$\;
\lnl{line:initM}Initialise $M[|\mathcal{C}|][|T|] \leftarrow 0$\;
\lnl{line:initV}Initialise survivor set $\mathcal{V} \leftarrow \emptyset$\;
\lnl{line:forclause}\ForEach{clause $c_i \in \mathcal{C}$}{
  \lnl{line:forop}\ForEach{operator $o \in \mathcal{O}$}{
    \lnl{line:mutate}$\mathcal{S}_m \leftarrow \textsc{Mutate}(\mathcal{U}, S, c_i, o)$\;
    \lnl{line:formutantspec}\ForEach{mutated specification $S_m \in \mathcal{S}_m$}{
      \lnl{line:filter}\lIf{$S_m$ is malformed, duplicate, inapplicable}{reject}
      \lnl{line:genmutprog}$P_m \leftarrow \mathcal{G}(S_m)$\;
      \lnl{line:genfail}\lIf{code generation fails}{reject}
      \lnl{line:runtests}Run $T$ on $P_m$\;
      \lnl{line:testverdict}\uIf{some test fails}{
        \lnl{line:killed}mark mutant killed and merge failing tests into $M[c_i]$\;
      }\Else{
        \lnl{line:survived}mark mutant survived and add $(S_m,P_m,c_i)$ to $\mathcal{V}$\;
      }
    }
  }
}
\lnl{line:metrics}Compute SC and GR from $M$\;
\lnl{line:diagnose}$\mathcal{R} \leftarrow \textsc{DiagnoseSurvivors}(\mathcal{J}, S, P, \mathcal{V})$\;
\lnl{line:return}\Return outcomes, $M$, SC, GR, $\mathcal{R}$\;
\end{algorithm}

Algorithm~\ref{alg:pipeline} gives the end-to-end procedure. It first generates the reference program (Line~\ref{line:refgen}) and keeps the task only if that program passes $T$ (Line~\ref{line:refguard}); otherwise, later mutant failures could reflect an already failing original prompt. The algorithm then calls the decomposer $\mathcal{D}$, initialises the clause-test matrix $M$, and initialises the survivor set $\mathcal{V}$ (Lines~\ref{line:decompose} to~\ref{line:initV}).

The main loop is clause-centred (Lines~\ref{line:forclause} to~\ref{line:survived}). The nested loops select each clause and operator, then construct mutated specifications for that pair (Lines~\ref{line:forclause} to~\ref{line:mutate}). For each mutated specification, the algorithm filters invalid attempts, generates a mutant program when possible, rejects generation failures, and executes the remaining programs against $T$ (Lines~\ref{line:formutantspec} to~\ref{line:runtests}). 
We call \textit{evaluable mutants} the mutants that reach this point without being rejected.
The algorithm then inspects the test verdict (Line~\ref{line:testverdict}): a failing test kills the mutant and OR-aggregates the failing-test vector into $M[c_i]$ (Line~\ref{line:killed}), while a passing mutant is retained as a survivor (Line~\ref{line:survived}). Thus, $M$ records observed test sensitivity to clause mutations, while survival itself contributes no coverage evidence. Finally, \name computes SC and GR from $M$ (Line~\ref{line:metrics}), diagnoses survivors separately (Line~\ref{line:diagnose}), and returns both measurement and diagnostic artefacts (Line~\ref{line:return}).

The remainder of this section details the three main stages compressed in Algorithm~\ref{alg:pipeline}: constructing specification mutants, converting mutant executions into coverage evidence, and diagnosing survivors.

\begin{table*}[t]
\centering
\caption{Mutation operators of \name.}
\label{tab:mutation-operators}
\small
\renewcommand{\arraystretch}{1.18}
\setlength{\tabcolsep}{4pt}
\begin{tabular}{@{}p{0.16\textwidth}p{0.34\textwidth}p{0.22\textwidth}p{0.24\textwidth}@{}}
\toprule
\textbf{Operator} &
\textbf{Simulated specification fault} &
\textbf{Original fragment} &
\textbf{Mutated fragment} \\
\midrule

Weaken &
A stated constraint is relaxed, allowing behaviours that the original specification ruled out. &
``all elements must be positive'' &
``\textit{at least one} element must be positive'' \\

Substitute &
A stated objective, type, direction, or domain value is replaced by a same-category alternative. &
``count vowels in the string'' &
``count \textit{consonants} in the string'' \\

Negate &
A predicate, polarity word, or decision condition is flipped. &
``it is possible to form the target string'' &
``it is \textit{impossible} to form the target string'' \\

Perturb &
A small quantitative condition is changed, such as a bound, comparison, arithmetic expression, or numeric literal. &
``at most 100 items'' &
``at most \textit{101} items'' \\

Incorrect Example &
A concrete value in an example is wrong, while the surrounding requirement remains unchanged. &
``example: f(2,3) returns 5'' &
``example: f(2,3) returns \textit{6}'' \\

Requirement Inconsistency &
One stated requirement is changed while another related requirement still encodes the original rule. &
``read exactly $N$ integers; the second line contains $A_1,\ldots,A_N$'' &
``read exactly $\textit{M}$ integers; the second line contains $A_1,\ldots,A_N$'' \\

Example Inconsistency &
A stated requirement is changed while an example still reflects the original requirement. &
``return both count and sum; example: [2,3] gives (2,5)'' &
``return \textit{only the count}; example: [2,3] gives (2,5)'' \\

\bottomrule
\end{tabular}
\end{table*}

\subsection{From Specifications to Mutants}
\label{sec:approach:mutants}

The \textit{NL Specification}, \textit{Clauses}, and \textit{Spec Mutant Generation} components in Figure~\ref{fig:smt_overview} show how \name moves from the original spec to the mutated spec.

\subsubsection{Clause Decomposition}
The clause decomposer $\mathcal{D}$ maps $S$ to a set of clauses $\mathcal{C}=\{c_1,\ldots,c_n\}$.\footnote{Note that, due to the space constraints, all LLM prompt templates for clause decomposition, LLM-guided mutation, survivor judging, requirement-emphasis regeneration, and mutation-guided test generation are provided in the artefact (\new{see \nameref{sec:data}}).} Clauses are preferred over surface textual units because document boundaries reflect formatting and syntax, whereas \name needs behavioural units. For example, in Figure~\ref{fig:example_matrix}, the specification is decomposed into two such units: one clause for selecting the smallest non-negative integer, and one clause for returning $-1$ when no non-negative integer exists. These clauses are not sentence fragments, but separately testable obligations in the specification. Each clause records a short behavioural constraint and a verbatim quote anchor from $S$. The quote anchor ties each generated mutant back to the text that the developer actually wrote, and prevents the mutator from rewriting the whole task statement when only one clause is meant to change.

\new{In our evaluation, the decomposer extracted 6--39 clauses per LiveCodeBench specification and 1--19 per HumanEval+ specification. We count each clause separately for coverage even when its meaning depends on another clause. In Figure~\ref{fig:example_matrix}, for example, ``no such integer'' in $c_2$ refers back to ``non-negative integer'' in $c_1$. The Requirement Inconsistency and Example Inconsistency operators model edits that leave a related requirement or example out of date (Table~\ref{tab:mutation-operators}).}

\subsubsection{Fault Model and Mutation Operators}

In line with the intuition behind the competent programmer hypothesis in classical mutation testing, we design mutants to model small, plausible faults rather than arbitrary rewrites. Each operator simulates a small mistake that a developer may make while writing or revising a specification, such as weakening a constraint, flipping a condition, perturbing a numeric bound, writing an incorrect example, or leaving two specification elements inconsistent.

Surface perturbations such as typographical errors, formatting changes, and paraphrases can affect generated code~\cite{wang2023recode,chen2026nlperturbator}. However, we target specification adequacy rather than generator robustness to textual variation. We therefore exclude meaning-preserving paraphrases and surface noise, as they do not define a clear requirement change that tests should detect. This design choice is aligned with recent work on prompt and requirement defects. Larbi et al.~\cite{larbi2025prompts} do not treat prompt defects as arbitrary paraphrases; they organise them around defect families such as ambiguity, contradiction, and incompleteness. Those families mirror long-studied requirements-quality concerns, where ambiguity, consistency, completeness, and correctness are central attributes of requirement quality~\cite{montgomery2022empirical}. We adopt the same design principle in seven operators: Weaken, Substitute, Negate, Perturb, Incorrect Example, Requirement Inconsistency, and Example Inconsistency. Table~\ref{tab:mutation-operators} lists these operators with representative mutations.

We note that a more aggressive mutation operator could change one rule and then propagate every dependent change through the surrounding prose, constraints, and examples, so that the mutated specification remains globally consistent. We deliberately avoid designing operators this way because we argue that they no longer model the small local mistakes that developers often make while revising a specification. \name therefore keeps mutations local, and uses the inconsistency operators when the simulated fault is precisely that a developer changed one part of the specification but left related text or examples unchanged.

For each clause-operator pair, \name first uses deterministic mutation rules when the text contains a semantic slot matched by our rule set. These rules instantiate the Weaken, Negate, Perturb, and Substitute operators. They follow prior rule-based treatments of prompt defects~\cite{larbi2025prompts} and target recurring programming-specification levers such as objective words, ordering terms, polarity words, type and domain words, comparison symbols, arithmetic symbols, and numeric literals. Our implementation contains 151 fixed templates; the full rule set is included in the online artefact (\new{see \nameref{sec:data}}). For example, a deterministic rule may replace `vowels' with `consonants' for Substitute, `possible' with `impossible' for Negate, an integer bound $n$ with $n+1$ for Perturb, or `all' with `at least one' for Weaken.

\new{To add a template, an user may identify a recurring expression and manually check candidate edits in context to determine whether they introduce the fault specified by the operator. We used the same library for LiveCodeBench and HumanEval+; a template can be reused on a new task when a clause uses a matching expression in the same semantic role.}

Not every operator instance can be reduced to a pre-defined template. Deterministic rules make simple mutations reproducible and cheap, whereas LLM-guided mutations can handle mutations that require context-sensitive weakening or controlled inconsistency between related requirements and examples. For an LLM-guided mutation, \name asks the mutator to mutate the text and return the mutated text with the target span and replacement text. \name applies this record to the original specification to form $S_m$, which is then passed to the generator to obtain mutant programs, $P_m=\mathcal{G}(S_m)$. A mutation attempt is rejected if code generation fails or execution cannot be performed.

\subsection{From Mutants to Coverage}
\label{sec:approach:coverage}

The \textit{Mutant Evaluation} component in Figure~\ref{fig:smt_overview} turns executions of mutant programs into evidence about specification coverage. For each mutated specification $S_m$, \name runs the generated mutant program $P_m$ against the test suite $T$. If at least one test fails, the mutant is killed. If all tests pass, the mutant survives; we refer to such mutants as survivors. The verdict is attached to the mutant, but it is observed through the behaviour of the generated mutant program.

Mutation results populate the clause-test matrix $M$. Rows correspond to decomposed clauses and columns correspond to tests. When a killed mutant from clause $c_i$ fails test $t_j$, \name sets $M[c_i][t_j]=1$. If several killed mutants target the same clause, their failing-test vectors are OR-aggregated into that clause row. The row view of $M$ measures Specification Coverage (SC). A clause is covered when at least one evaluable mutation of that clause is killed by some test:
\begin{equation}
\label{eq:sc}
\text{SC}(S,T)=
\frac{|\{c_i:\exists t_j,\;M[c_i][t_j]=1\}|}
     {|\mathcal{C}_{\text{all}}|}
\end{equation}
where $\mathcal{C}_{\text{all}}$ contains every decomposed clause. Clauses for which no operator produced an evaluable mutant remain in the denominator and are reported separately from clauses whose evaluable mutants all survived. SC extends specification coverage from formal specifications~\cite{ammann1999specification} to NL specifications by replacing model checking with generation plus execution, and by using clauses as coverage units. 

Unlike classical mutation testing, \name does not use the aggregate kill ratio (i.e., mutation score) as the primary adequacy measure. In code mutation, the mutant is already an executable program fault, so the mutation score directly measures how often tests detect seeded program changes, modulo equivalent mutants. In NL-spec mutation, survival can also arise upstream of testing when the generator ignores or absorbs the mutated requirement before it becomes executable behaviour. The aggregate kill ratio therefore cannot by itself distinguish weak tests from generator insensitivity. \name instead maps killed mutants back to their source clauses, so coverage is measured over the specification rather than over the generated mutants.

The column view of $M$ measures test grounding. A test is grounded when its outcome changes under at least one killed clause mutation, giving observable evidence that the test is sensitive to some stated requirement. The Grounding Ratio (GR) is:
\begin{equation}
\label{eq:gr}
\text{GR}(S,T)=
\frac{|\{t_j:\exists c_i,\;M[c_i][t_j]=1\}|}{|T|}
\end{equation}
GR is therefore a conservative evidence measure. A grounded test has observable support from at least one killed clause mutation; an ungrounded test lacks such support under the current mutation set, but is not thereby proved invalid or useless. We acknowledge that the scope of this evidence is bounded by the available operators and generated mutants: GR can only observe requirements for which \name produces test-detectable mutations.

\subsection{From Survivors to Diagnosis}
\label{sec:approach:diagnosis}

The \textit{Survivor Diagnosis} component in Figure~\ref{fig:smt_overview} interprets surviving mutants. In classical code mutation, the mutant is already an executable program: if it survives, the usual explanations are that the tests did not expose the changed behaviour or that the mutant is equivalent. NL-spec mutation adds an earlier interpretation step. A changed requirement must first be reflected by the generator before it can become program behaviour, and only then can the tests observe it. A survivor therefore does not, by itself, identify weak tests. It may instead indicate that the generator ignored the changed requirement, that surrounding specification text preserved the original behaviour, or that the mutation was behaviourally benign. The empirical results in Section~\ref{sec:results:rq1} show that such survivors are common, so \name diagnoses them rather than treating survival as a single mutation-testing outcome.

To separate these causes, \name applies the LLM-based judge $\mathcal{J}$ to each survivor. Each survivor has already passed the benchmark tests, so $P_m$ and the reference program $P$ are indistinguishable on the tested inputs. We prompt $\mathcal{J}$ with the original specification, the mutated specification, the intended mutation change, and the two generated programs, and ask two questions. First, \textit{does $P_m$ reflect the requirement change introduced in $S_m$?} Second, \textit{does $P_m$ appear behaviourally distinguishable from $P$ beyond the benchmark tests, considering inputs valid under the original specification?} Table~\ref{tab:survivor-diagnosis-matrix} combines these two judgements. Case (b) indicates test weakness, because the mutation is reflected but not exposed by the tests. Case (c) indicates that the mutation was not reflected, often because the generator ignored it or surrounding text preserved the original behaviour. Case (d) indicates a generator-fidelity problem, because the program changes for reasons not attributable to the intended mutation. Case (a) is discarded or deprioritised because the mutation is behaviourally benign or redundant. These cases determine the next action: generate a targeted test, revise or simplify the specification, inspect generator fidelity, or discard the mutant.

\begin{table}[t]
\centering
\caption{Survivor diagnosis matrix.}
\label{tab:survivor-diagnosis-matrix}
\small
\renewcommand{\arraystretch}{1.12}
\setlength{\tabcolsep}{5pt}
\begin{tabular}{@{}c|c|c@{}}
\toprule
\cmidrule(lr){2-3}
&
\textbf{Equivalent} &
\textbf{Not Equivalent} \\
\midrule
\makecell[c]{\textbf{Reflected}} &
\makecell[c]{\textbf{(a)}\\\textit{Equivalent}\\\textit{or redundant}} &
\makecell[c]{\textbf{(b)}\\\textit{Test}\\\textit{weakness}} \\
\midrule
\addlinespace[4pt]
\makecell[c]{\textbf{Not}\\\textbf{Reflected}} &
\makecell[c]{\textbf{(c)}\\\textit{Mutation}\\\textit{not reflected}} &
\makecell[c]{\textbf{(d)}\\\textit{Generator}\\\textit{fidelity}} \\
\bottomrule
\end{tabular}
\end{table}

Each case determines a different follow-up, two of which we evaluate in this paper. The purpose is not simply to kill more mutants, but to determine whether missing SC can be improved by new tests or whether the changed requirement fails to control generation. Case (a) is usually deprioritised because the reflected mutation provides no clear behavioural distinction from the reference program. However, if the mutation changes an input boundary, domain, or precondition, we keep it as a test-generation case: although the benchmark tests do not distinguish the two programs, the mutation identifies a boundary or input condition that the current suite has not explicitly challenged. Case (b) is the direct test-weakness case: the mutation reaches the generated program, but the tests do not expose it. We therefore apply mutation-guided test generation to case (b) and to this boundary/domain/precondition subset of case (a), treating a generated killing test as additional clause-test coverage for the mutated clause. Cases (c) and (d) instead point to generation rather than testing: in case (c), the generator ignores or absorbs the mutated requirement, while in case (d), the generated program changes but fails to implement the mutation faithfully. For these cases, we regenerate code after emphasising the changed requirement and check whether the regenerated program reflects the mutation. Section~\ref{sec:setup} describes this action-evaluation protocol, and Section~\ref{sec:results:rq3} describes how the LLM-guided actions are instantiated in detail.


\section{Experimental Setup}
\label{sec:setup}

\subsection{Research Questions}
\label{sec:setup:rqs}

\noindent\textbf{RQ1 (Specification Sensitivity)}: \textit{How often do NL-spec mutations lead to behaviour that tests distinguish from the reference program, and where does this evidence appear in the specification?}
RQ1 reports mutant outcomes as the first step towards specification-level evidence. We report evaluable, killed, and surviving mutants overall and by operator, then map killed mutants back to their source clauses to compute SC and GR. This separates mutant-level outcomes from evidence about which specification clauses and tests are supported by killed-mutant behaviour.

\smallskip
\noindent\textbf{RQ2 (Survivor Diagnosis)}: \textit{What do surviving NL-spec mutants reveal?}
 RQ2 reports how the surviving mutants are distributed across the survivor-diagnosis matrix. This shows whether survival is mainly a missing-test signal, an equivalent or redundant mutation, a mutation-not-reflected case, or a generator-fidelity case. 
 
\smallskip
\noindent\textbf{RQ3 (Actions)}: \textit{Can survivor diagnosis guide actions that improve or explain missing specification coverage?} RQ3 reports the outcomes of two follow-up routes: mutation-guided test generation and requirement-emphasis regeneration. We measure whether generated tests add clause-test matrix entries and improve SC, and whether requirement emphasis can make previously ignored mutations shape the regenerated program.

\subsection{Evaluation Setting}
\label{sec:setup:eval-setting}
  
We evaluate \name on two code-generation benchmarks. LiveCodeBench~\cite{jain2025livecodebench} records problem release dates, allowing us to construct a split with a lower risk of the generator's training contamination. We use the 102 tasks released on or after 1st October 2024. HumanEval+ augments the HumanEval tasks~\cite{chen2021codex} with the stronger EvalPlus test suite~\cite{liu2023evalplus}; we use all 164 tasks. Unlike the LiveCodeBench split, HumanEval+ does not provide the same post-cutoff control. Including both settings is important because memorisation may affect the experiment: a generator that recognises a task may reproduce a familiar solution rather than respond to the mutated specification.

As in classical mutation testing, we assume that the original artefact is correct. For each task, we generate ten reference programs from $S$ and execute the benchmark tests. We retain a task only if all ten reference-generation trials produce programs that pass the benchmark tests. After this filtering, 54 LiveCodeBench tasks and 153 HumanEval+ tasks remain.

The generator LLM under test is OpenAI's o4-mini, run with reasoning effort set to high and temperature 0. All LLM-supported steps other than program generation use OpenAI's GPT-5.4 as an auxiliary LLM: it implements the clause decomposer, LLM-guided mutation, survivor judging, requirement-emphasis regeneration, and mutation-guided test generation. To assess sensitivity to this auxiliary LLM, we rerun the mutation-analysis path with GPT-5.4-mini while keeping the generator, benchmarks, prompts, and other settings unchanged. This check covers the first 30 tasks from each benchmark.

We note that we do not use traditional code mutation as a baseline because it tests a different artefact. A downstream comparison is possible, for example, by asking whether code mutants or NL-spec mutants provide more useful guidance for additional test generation. However, the generated tests also target different gaps: code-mutation-guided tests aim to kill code-level mutants, whereas \name-guided tests aim to exercise NL clauses whose mutations expose missing specification coverage. Such a study would be interesting, but not a direct baseline for the research questions studied in this paper.

\subsection{Configurations}
\label{sec:setup:configurations}

We run the seven mutation operators from Section~\ref{sec:approach:mutants}. Deterministic rules are attempted before LLM-guided mutation. When a clause contains semantic slots matched by our rule set, these rules may enumerate up to 64 mutant attempts for an eligible clause-operator pair; otherwise, they produce no attempt. LLM-guided mutation requests one mutant for each applicable clause-operator pair. This configuration lets deterministic rules cheaply enumerate local mutation opportunities, while keeping the more expensive LLM-guided mutation budget fixed and comparable across clause-operator pairs.
Accepted mutated specifications use the same generator settings as reference generation. For survivor actions, we run one round of mutation-guided test generation with up to three tests per routed survivor. For regeneration-routed survivors, we run one requirement-emphasis regeneration per survivor. We analyse the cost of these LLM-supported steps in Section~\ref{sec:discussion}.

\section{Results}
\label{sec:results}

\subsection{RQ1. Specification Sensitivity}
\label{sec:results:rq1}

\begin{table}[t]
\centering
\caption{Mutation outcome summary.}
\label{tab:benchmark-summary}
\small
\resizebox{\columnwidth}{!}{%
\begin{tabular}{@{}lrrrrr@{}}
\toprule
\textbf{Benchmark} & \textbf{Attempted} & \makecell{\textbf{Ref.}\\\textbf{valid}} & \textbf{Clauses} & \makecell{\textbf{Eval.}\\\textbf{mutants}} & \textbf{Killed (\%)} \\
\midrule
LiveCodeBench & 102 & 54 & 966 & 2,061 & 708 (34.4\%) \\
HumanEval+ & 164 & 153 & 964 & 2,029 & 854 (42.1\%) \\
\midrule
Total & 266 & 207 & 1,930 & 4,090 & 1,562 (38.2\%) \\
\bottomrule
\end{tabular}%
}
\end{table}

RQ1 asks how often NL-spec mutations lead to behaviour that tests distinguish from the reference program, and where that evidence appears in the specification. Table~\ref{tab:benchmark-summary} summarises the benchmark evaluation. Of 266 attempted tasks, 207 satisfy the reference-generation criterion, yielding 1,930 clauses and 4,090 evaluable NL-spec mutants. The benchmark tests kill 1,562 mutants (38.2\%) and leave 2,528 survivors (61.8\%). The two mutation mechanisms differ before test execution. Deterministic rules make 2,415 mutation attempts and yield 2,066 evaluable mutants (85.5\%), because they apply only when a clause contains a slot matched by the rule set. LLM-guided mutation makes 3,433 attempts and yields 2,024 evaluable mutants (59.0\%), because it applies across broader clause-operator pairs but is more often filtered, duplicated, or rejected before becoming evaluable. At the clause level, 716 clauses have at least one killed mutant, 897 have evaluable mutants but only survivors, and 317 have no evaluable mutant. Thus, mean SC is 39.4\%, mean SC over evaluable clauses is 44.0\%, and mean GR is 92.0\%.

These aggregate results should be read as mutant outcomes in the end-to-end setting of \name. The benchmark suites provide strong input-output oracles for small, self-contained programming tasks, but the relatively low percentage killed, 38.2\%, is still not directly comparable to a conventional code-mutation score. Code mutation modifies the executable artefact directly, so the seeded change is already available for tests to exercise. An NL-spec mutant must first pass filtering, be interpreted by an LLM generator, and produce a generated program whose behavioural difference is exposed by the tests. Survival therefore remains informative, because it identifies cases where the specification mutation does not become distinguishable under the current tests.

\begin{figure}[t]
\centering
\begin{subfigure}[t]{\columnwidth}
\centering
\includegraphics[width=0.75\linewidth]{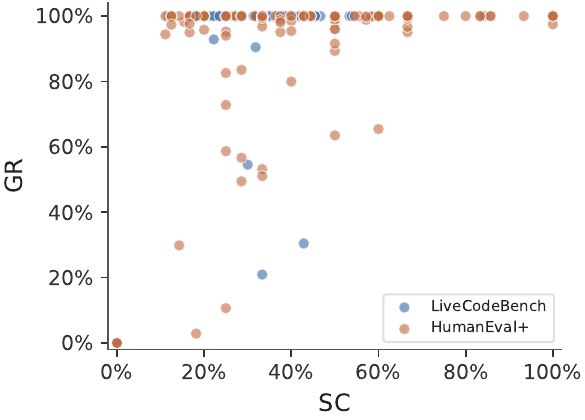}
\caption{SC and GR by task.}
\label{fig:task_sc_gr}
\end{subfigure}\\[20pt]
\begin{subfigure}[t]{\columnwidth}
\centering
\includegraphics[width=0.75\linewidth]{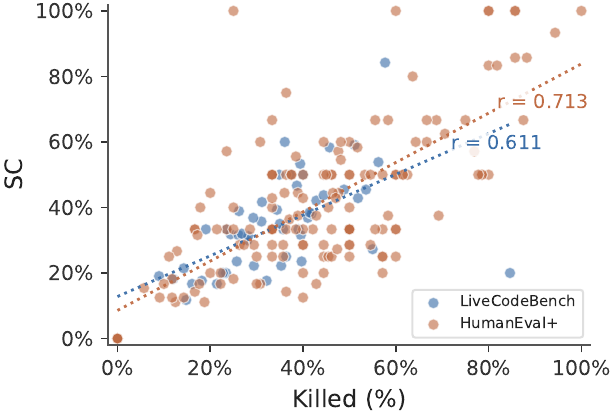}
\caption{Percentage killed and SC by task.}
\label{fig:task_kill_ratio_sc}
\end{subfigure}
\caption{Task-level relationship between mutant outcomes, SC, and GR. Each point corresponds to one task.}
\label{fig:task_level_sensitivity}
\end{figure}

The contrast between SC and GR explains what this aggregate result does and does not show. GR is high because many benchmark tests exercise core functional behaviour: once a mutation to a central clause is killed, many tests become grounded at once. SC asks a stricter clause-level question: whether each decomposed clause has its own killed-mutant evidence. The combination of high GR and lower SC therefore suggests that the benchmark tests are strongly tied to core task behaviour, while other clauses remain unexercised, absorbed, or without an evaluable mutant. Figure~\ref{fig:task_level_sensitivity} shows this pattern at the per-task level. Figure~\ref{fig:task_sc_gr} shows many tasks with GR near 100\% while SC remains substantially lower, consistent with tests concentrating on core task behaviour. Figure~\ref{fig:task_kill_ratio_sc} shows that the percentage of killed mutants and SC are positively correlated within each benchmark (Pearson $r=0.611$ for LiveCodeBench and $r=0.713$ for HumanEval+), but not interchangeable: a task can kill many mutants while still lacking killed-mutant evidence for many clauses. This is why RQ1 reports mutant outcomes and clause-level coverage evidence separately.


\begin{table}[t]
\centering
\caption{Operator-level mutation outcomes.}
\label{tab:operator-results}
\small
\setlength{\tabcolsep}{3pt}
\begin{tabular}{@{}lrrrr@{}}
\toprule
\textbf{Operator} & \makecell{\textbf{Eval.}\\\textbf{Mutants}} & \textbf{Killed} & \textbf{Survived} & \makecell{\textbf{Killed}\\\textbf{(\%)}} \\
\midrule
Example Inconsistency & 179 & 129 & 50 & 72.1\% \\
Requirement Inconsistency & 265 & 159 & 106 & 60.0\% \\
Negate & 504 & 283 & 221 & 56.2\% \\
Perturb & 1,234 & 482 & 752 & 39.1\% \\
Substitute & 1,117 & 408 & 709 & 36.5\% \\
Weaken & 266 & 61 & 205 & 22.9\% \\
Incorrect Example & 525 & 40 & 485 & 7.6\% \\
\bottomrule
\end{tabular}
\end{table}

The operator-level results show that \name is sensitive to the kind of specification evidence changed by a mutation. Table~\ref{tab:operator-results} shows substantial variation across operators. Inconsistency-inducing operators are most often killed: Example Inconsistency has 72.1\% killed mutants and Requirement Inconsistency has 60.0\%. These operators create conflicting specification evidence, so the generated program is more likely to expose a behavioural difference that tests can detect. By contrast, Incorrect Example has only 7.6\% killed mutants: the prose still states the original behaviour, and only a concrete example value is wrong. This suggests that the generator usually treats surrounding requirement text as more authoritative than an isolated incorrect example. Thus, examples affect generation most strongly when they interact with changed requirements, not when a single example value is changed in isolation.

Finally, we check \name's sensitivity to the auxiliary LLM by rerunning the first 30 tasks from each benchmark with GPT-5.4-mini, keeping the code generator fixed. Compared with GPT-5.4, GPT-5.4-mini yields fewer evaluable mutants and lower killed percentages on both LiveCodeBench (416 vs. 468 mutants, 36.5\% vs. 40.0\% killed) and HumanEval+ (197 vs. 242 mutants, 32.5\% vs. 42.6\% killed). SC remains broadly comparable (37.4\% vs. 29.4\% and 45.7\% vs. 47.1\%). Thus, changing the auxiliary LLM affects the exact mutants produced, but not the basic interpretation of RQ1: in both configurations, a large fraction of evaluable NL-spec mutants survive and therefore require diagnosis.

\begin{tcolorbox}[boxrule=0pt,frame hidden,sharp corners,enhanced,
borderline north={1pt}{0pt}{black},
borderline south={1pt}{0pt}{black},
boxsep=2pt,left=2pt,right=2pt,top=2.5pt,bottom=2pt]
\textbf{Answer to RQ1:}
The benchmark tests detect many NL-spec mutations, but killed-mutant evidence is concentrated in a subset of clauses. They kill 1,562 of 4,090 evaluable mutants, yielding mean SC of 39.4\% and mean GR of 92.0\%. Thus, many tests are grounded in core task behaviour, but fewer than half of clauses have killed-mutant evidence. The use of smaller LLM preserves this qualitative pattern, leaving a large survivor set that must be diagnosed rather than treated as a single outcome.
\end{tcolorbox}

\subsection{RQ2. Survivor Diagnosis}
\label{sec:results:rq2}

\begin{table}[!t]
\centering
\caption{Observed survivor counts on the diagnosis matrix from Table~\ref{tab:survivor-diagnosis-matrix}.}
\label{tab:survivor-results}
\small
\renewcommand{\arraystretch}{1.18}
\setlength{\tabcolsep}{5pt}
\begin{tabular}{@{}c|c|c@{}}
\toprule
&
\textbf{Equivalent} &
\textbf{Not Equivalent} \\
\midrule
\makecell[c]{\textbf{Reflected}} &
\makecell[c]{\textbf{(a)}\\\textit{Equivalent}\\\textit{or redundant}\\[2pt]\textbf{107} (4.2\%)} &
\makecell[c]{\textbf{(b)}\\\textit{Test}\\\textit{weakness}\\[2pt]\textbf{27} (1.1\%)} \\
\midrule
\addlinespace[4pt]
\makecell[c]{\textbf{Not}\\\textbf{Reflected}} &
\makecell[c]{\textbf{(c)}\\\textit{Mutation}\\\textit{not reflected}\\[2pt]\textbf{2,190} (86.6\%)} &
\makecell[c]{\textbf{(d)}\\\textit{Generator}\\\textit{fidelity}\\[2pt]\textbf{202} (8.0\%)} \\
\bottomrule
\end{tabular}
\end{table}

RQ2 diagnoses surviving NL-spec mutants using the equivalence/reflection matrix from Section~\ref{sec:approach:diagnosis}. Every survivor analysed here has already passed the benchmark tests, so the tests alone cannot explain the survival outcome. Table~\ref{tab:survivor-results} shows that survival is dominated by `Not Reflected' cases: 2,190 survivors (86.6\%) are equivalent and not reflected, and another 202 (8.0\%) are not equivalent but still not reflected. Only 27 survivors (1.1\%) fall into case (b), the category that most directly indicates a missing test.

This distribution is the key empirical difference from classical code mutation testing. A code mutation directly changes the executable artefact; if the mutant survives, the usual explanations are weak tests or equivalence. In NL-spec mutation, the changed requirement must first be interpreted by the generator. If the generator ignores the mutation, preserves the original behaviour from surrounding specification text, or produces a change that does not implement the mutation, the mutant can survive without indicating a weak test suite. This is exactly what the diagnosis shows: most survivors are not unresolved testing obligations, but evidence that the mutation did not faithfully shape the generated program.

The survivor diagnoses also provide a direct view of whether training-data contamination in the generator affects mutation outcomes, complementing RQ1. As shown in Table~\ref{tab:benchmark-summary}, HumanEval+ has a much higher reference-generation rate than LiveCodeBench: 153 of 164 tasks satisfy the reference-generation criterion, compared with 54 of 102 LiveCodeBench tasks. This is consistent with the possibility that HumanEval+ contains tasks or close variants seen during training. If such contamination caused the generator to reproduce memorised solutions despite mutated specifications, we would expect a larger share of case (c), where the generated program remains equivalent to the reference and does not reflect the mutation. HumanEval+ does show a somewhat higher case (c) share than LiveCodeBench (89.4\% vs. 84.2\%), but the same diagnosis dominates both benchmarks. Thus, training data contamination may partly explain the higher case (c) share on HumanEval+, but it is not the whole explanation. The post-cutoff LiveCodeBench split is also dominated by case (c), showing that not-reflected survivors arise even when contamination risk is lower.

\begin{tcolorbox}[boxrule=0pt,frame hidden,sharp corners,enhanced,
borderline north={1pt}{0pt}{black},
borderline south={1pt}{0pt}{black},
boxsep=2pt,left=2pt,right=2pt,top=2.5pt,bottom=2pt]
\textbf{Answer to RQ2:}
Most surviving NL-spec mutants are not direct weak-test signals. The dominant diagnosis is `Mutation not reflected', where the mutated requirement does not faithfully shape the generated program. Survivor diagnosis therefore separates survival into distinct signals, only some of which call for additional tests; the others point to specification redundancy, generator insensitivity, or benign mutations.
\end{tcolorbox}

\subsection{RQ3. Actions}
\label{sec:results:rq3}

RQ3 asks whether survivor diagnosis can guide actions that either add clause-level evidence or explain why such evidence is not obtained. For test-generation cases, we prompt the auxiliary LLM with the original specification, the mutated specification, the source clause, the mutation description, and the reference and mutant programs. The prompt asks for tests that should pass on the reference program but fail on the mutant program. This set contains 119 survivors as shown in Table~\ref{tab:survivor-results}: the 27 case (b) survivors, plus 92 reflected case (a) survivors whose mutations change an input boundary, domain, or precondition. Although these 92 mutants were not distinguished by the benchmark tests, they still identify a reflected boundary or input-condition change that the existing tests may not exercise. We therefore route them to mutation-guided test generation rather than immediately discarding them.

Mutation-guided test generation kills 30 of the 119 routed survivors: 7 from case (b) and 23 from case (a). These tests correspond to 25 unique clauses in the clause-test matrix. Importantly, 20 of these clauses were previously uncovered; since all 30 successes occur in LiveCodeBench, this one-round action raises overall mean SC from 39.4\% to 40.1\%, and LiveCodeBench mean SC from 33.8\% to 36.4\%. The generated tests directly exercise the requirement changed by the mutation. Most expose input-contract distinctions, where the reference program rejects the generated input but the mutant program accepts it under the mutated specification. A smaller set of nine cases executes normally on both programs and exposes output differences for core-behaviour mutations. HumanEval+ yields no additional kills, suggesting that the stronger EvalPlus suite already covers many of these residual distinctions.

For cases (c) and (d), the action we evaluate is requirement emphasis rather than more test generation. We regenerate code after augmenting the mutated specification with a focus block that repeats the changed requirement and locally marks it as requiring attention, while keeping the code-generation prompt and generator settings otherwise unchanged. We then check whether the regenerated program reflects the mutation. Across 2,392 cases, only 260 regenerated programs reflect the changed requirement; 2,116 still do not reflect it, and 16 attempts fail during code generation.

This result sharpens the interpretation of cases (c) and (d). The 260 reflected cases suggest that some survivors arise because the changed requirement was present but not salient enough to steer generation. The much larger failed group has a different meaning: even after the requirement is repeated and emphasised, the generated program still reconstructs behaviour inconsistent with the mutation. For a developer, this is not primarily a request for more tests. It suggests that the highlighted clause has little independent influence on generation, perhaps because surrounding specification text still encodes the original behaviour or because the generator follows a learned task pattern. This signal is not necessarily negative. If surrounding specification text consistently preserves the original behaviour, the survivor may indicate useful redundancy: the specification contains multiple cues that protect the intended behaviour against a local mistake. If, instead, repeated text makes it unclear which requirement controls generation, the developer should simplify or clarify the specification. Such survivors identify clauses whose influence is conditional on the surrounding specification: changing the clause alone does not alter generation, so the developer must decide whether the surrounding text is useful redundancy or whether the specification should be simplified.

\begin{tcolorbox}[boxrule=0pt,frame hidden,sharp corners,enhanced,
borderline north={1pt}{0pt}{black},
borderline south={1pt}{0pt}{black},
boxsep=2pt,left=2pt,right=2pt,top=2.5pt,bottom=2pt]
\textbf{Answer to RQ3:}
Survivor diagnosis changes the appropriate follow-up action. Mutation-guided test generation kills 30 of 119 routed survivors and creates new killed-mutant evidence for 20 previously uncovered clauses. By contrast, when the generated program ignored or misimplemented the mutation, requirement emphasis changes the outcome in only 260 of 2,392 cases. Many survivors therefore point not to missing tests, but to generator insensitivity or clauses that do not independently steer generation.
\end{tcolorbox}


\section{Discussion}
\label{sec:discussion}

\textit{Cost and efficiency}. Since \name uses LLMs at several stages, its running cost can be a practical concern. \name uses one clause-decomposition call per task, one call per LLM-guided mutation attempt, one generator call per mutant that reaches code generation, and one judge call per survivor. In our evaluation, this averages 50 calls per task; with o4-mini for code generation and GPT-5.4 for auxiliary mutation and judging, the average cost is about \$0.22 per task. One practical way to reduce this cost would be clause-stratified sampling: allocate a small mutant budget to each decomposed clause, so that the reduced run remains aligned with SC rather than spending most of its budget on clauses with many local mutation opportunities.

\textit{Mutant quality and fault coupling}. A good NL-spec mutant is not merely one that is often killed. As in classical mutation testing, useful mutants should be distinct from other mutants and should ideally couple to real faults. Our benchmarks do not contain real faulty specifications, so we do not claim to measure real fault coupling. If such datasets become available, coupling can be evaluated at two levels: whether the mutant changes the same clause or requirement dimension as the real fault, and whether tests derived from the mutant reveal the real fault. The additional generation step makes this evaluation more complex than in code mutation, because failed transfer may reflect weak tests, generator non-responsiveness, or a behavioural difference that is not observable under the available tests.

\textit{Specification improvement}. RQ2 and RQ3 suggest that \name can provide feedback beyond test adequacy. A surviving mutant may show that a clause is untested, but it may also show that the clause has little independent influence on generation, or that surrounding text usefully protects the intended behaviour against a local mistake. This points to a broader use of \name as feedback for specification improvement: developers could strengthen clauses that should control generation, remove or clarify repeated text when it creates ambiguity, or retain redundancy when it acts as a useful guard. 


\section{Threats to Validity}
\label{sec:threats}

\textit{Construct validity}. \name measures sensitivity to NL-spec mutations, not program correctness. A clause without killed-mutant evidence may still be important, and a grounded test may still have an incomplete oracle. The measurements also depend on the available mutation operators and generated mutants: GR can only observe requirements for which \name produces test-detectable mutations. We mitigate these threats by creating clause-test links only from execution evidence and by diagnosing survivors instead of treating all survived mutants as weak-test signals.

\new{We check quote anchors against the specification and filter malformed or duplicate clauses. We did not independently assess whether the extracted clauses capture every requirement with its intended meaning. In longer, less structured specifications, the decomposer may mistake explanatory text for a requirement or overlook a condition stated elsewhere. If it merges two obligations into one clause, a test that kills a mutant affecting just one of them covers the shared row.}

\textit{Internal validity}. Several stages of \name depend on LLM outputs, but this dependence is deliberate: \name targets AI-assisted development settings in which specifications, code, and tests may all be generated or revised by LLMs. We reduce avoidable variation by fixing model settings, using temperature 0, applying the reference-generation criterion, and reporting rejected, duplicate, inapplicable, killed, and surviving mutants separately.

\new{The judge assesses mutation reflection by asking whether the mutant program implements the intended change to the specification. It assesses behavioural equivalence by asking whether the mutant and reference programs behave the same on every input allowed by the original specification. Validating the four-way diagnosis therefore requires checking both judgements. An error on either judgement can affect the diagnosis counts in RQ2 and the choice of follow-up action in RQ3. We compute the SC and GR reported in RQ1 from test executions before survivor diagnosis.}

\textit{External validity}. We evaluate on LiveCodeBench and HumanEval+, which contain self-contained programming tasks. Results may differ for larger systems, multi-file projects, less structured industrial specifications, other generator models, or different test-suite styles. Like classical mutation testing, \name assumes a correct original artefact; we therefore include only tasks for which the original specification reliably produces reference programs that pass the benchmark tests.


\section{Conclusion}
\label{sec:conclusion}

This paper introduced \name, a mutation-testing technique for NL specifications in AI-assisted software development. \name mutates the specification, regenerates code, executes the existing tests, and maps killed mutants back to specification clauses and tests, yielding SC and GR. Our evaluation on LiveCodeBench and HumanEval+ shows that strong benchmark tests can still leave many specification clauses without killed-mutant evidence. More importantly, surviving NL-spec mutants are not a single weak-test signal. Survivor diagnosis separates missing-test cases from mutations that are not reflected in generated code, generator-fidelity failures, and equivalent or redundant mutants. This distinction changes the next action: some survivors guide tests that improve SC, while many others reveal clauses that do not independently control generation. \name therefore turns specification mutation from a single mutant-outcome measurement into a diagnostic view of how specifications, generators, and tests interact.

\section*{Data Availability}
\label{sec:data}
The implementation of \name, prompt templates, and experimental data are available \new{at \url{https://github.com/dbr7/spec-mutation-artifact-public}}.

\bibliographystyle{IEEEtran}
\balance
\bibliography{bibliography}

\end{document}